\documentclass[reprint,superscriptaddress]{revtex4-2}
\usepackage[T1]{fontenc}
\usepackage[utf8]{inputenc}
\usepackage{textcomp}
\usepackage{lmodern}
\usepackage{amsmath}
\usepackage{graphicx}
\usepackage{dcolumn}
\usepackage{bm}
\usepackage{siunitx}

\begin{document}
\preprint{APS/123-QED}

\title{Theory of Purcell-enhanced infrared hot-electron emission in silicon nanocavities}

\author{Anastasiia V.~Vladimirova}
\affiliation{Department of Electrical and Photonics Engineering, DTU Electro, Technical University of Denmark, Building 343, DK-2800 Kgs.~Lyngby, Denmark.}
\affiliation{NanoPhoton - Center for Nanophotonics, Technical University of Denmark, Ørsteds Plads 345A, DK-2800 Kgs.~Lyngby, Denmark.}
\author{Sergei Lepeshov}
\affiliation{Department of Electrical and Photonics Engineering, DTU Electro, Technical University of Denmark, Building 343, DK-2800 Kgs.~Lyngby, Denmark.}
\affiliation{NanoPhoton - Center for Nanophotonics, Technical University of Denmark, Ørsteds Plads 345A, DK-2800 Kgs.~Lyngby, Denmark.}
\author{Jelena Sjakste}
\affiliation{Laboratoire des Solides Irradi\'{e}s, CEA, Ecole Polytechnique, CNRS, Institut Polytechnique de Paris, 91120 Palaiseau, France}
\author{Søren Stobbe}
\affiliation{Department of Electrical and Photonics Engineering, DTU Electro, Technical University of Denmark, Building 343, DK-2800 Kgs.~Lyngby, Denmark.}
\affiliation{NanoPhoton - Center for Nanophotonics, Technical University of Denmark, Ørsteds Plads 345A, DK-2800 Kgs.~Lyngby, Denmark.}

\date{\today}

\begin{abstract}
We develop a stochastic model for the decay dynamics of hot electrons in the conduction band of silicon in the regime of high Purcell factors. We employ density-functional theory to calculate the electronic band structure and the phonon- and photon-scattering rates throughout the Brillouin zone. For bulk silicon, our model shows weak and spectrally broad hot-electron emission. We then choose the brightest optical transition within a near-infrared spectral range and consider a photonic cavity resonant with this transition. As the Purcell factor of the cavity increases, the spectrum develops a narrow feature at the chosen transition energy. For a Purcell factor of $F_{\rm P}=10^6$, we obtain a photon emission probability of approximately $50-70\%$ when the electron is initialized in the selected bright states and a probability of approximately $10^{-2}$ when the electron is excited below the electron affinity energy of silicon. Our model provides a framework for studying light-matter interactions between hot carriers and photonic cavities to engineer light sources including regimes of strongly enhanced light-matter interaction.
\end{abstract}

\maketitle

\section{\label{Intro} Introduction}
%
\begin{figure*}[t!]
\centering
\includegraphics[width=1\linewidth] {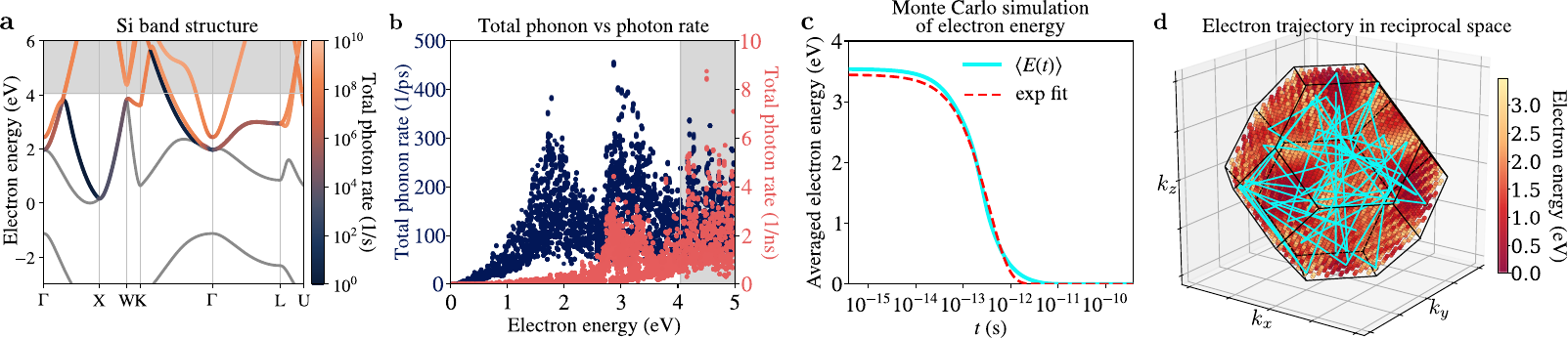}
\caption{\textbf{Electron dynamics in bulk Si.}
\textbf{a} Band structure of bulk Si along the high-symmetry paths. The energy zero point is set to the conduction-band minimum (CBM), and the band gap is corrected to $\SI{1.17}{\eV}$ using a scissor operator. The color scale shows the total electron-photon scattering rate for the highlighted bands. The lowest conduction band and the highest valence band are shown in gray because we aim to study only hot electrons, i.e., we only consider transitions within the conduction-band manifold and do not consider transitions from the lowest conduction band to the valence band. 
\textbf{b} Total electron-phonon (navy) and electron-photon (red) scattering rates as functions of the initial electron energy measured from the CBM.
In \textbf{a} and \textbf{b}, the gray shaded region indicates energies above the electron-affinity threshold, $E \geq \chi_{\rm Si} = \SI{4.05}{\eV}$.
\textbf{c} Mean electron energy as a function of time, averaged over $10^8$ Monte Carlo trajectories. Initial states are randomly sampled within the energy range $E_{\rm i} = \SI{3.54}{\electronvolt} \pm \Delta E$. The trajectory energies are interpolated onto a common time grid and averaged to obtain $\langle E(t) \rangle$. The solid line represents the simulated data, while the dashed line shows a single-exponential fit with a characteristic relaxation time of $\tau = 3.5\times10^{-13}\mathrm{s}$.
\textbf{d} Representative single-electron Monte Carlo trajectory in reciprocal space, with the dynamics restricted to the lowest conduction band for visualization. Each point represents a discretized $k$-point in the Brillouin zone, and the color indicates the electron energy measured from the CBM.}
\label{fig: Fig_1}
\end{figure*}

Optical transitions across the band gap of direct-band-gap semiconductors -- or transitions involving localized states deliberately created inside the band gap -- are the conventional mechanisms for light generation in semiconductor lasers and light-emitting diodes~\cite{schubert2006, coldren2012}. These approaches are highly efficient, but they bind light emission in a specific spectral band to a specific material platform, which often limits compatibility, integration, and availability of the light sources. This raises the question: is there a way to generate light in any targeted spectral band using an arbitrary material platform? From this perspective, silicon (Si) is a particularly important test case. Its indirect band gap, as illustrated by the band structure along a high-symmetry path in Fig.~\ref{fig: Fig_1}\textbf{a}, makes radiative recombination intrinsically inefficient. At the same time, Si is an attractive material platform due to its excellent electronic and mechanical properties, which have made it one of the most important materials for micro- and nanotechnologies~\cite{shekhar2024}.

Several mechanisms that bypass conventional band-gap and defect-state emission have been explored, including implementations in Si. Four-wave mixing in Si waveguides and microresonators has enabled optical parametric amplification~\cite{foster2006} and broadband frequency-comb generation~\cite{griffith2015, yu2016}. However, these approaches require an external optical pump, and the efficient frequency generation is constrained by phase-matching conditions and the dispersion of the optical structure. Free-electron-driven emission provides another route that is not constrained by the electronic band structure of the emitter. In particular, Cherenkov radiation has been observed in Si slabs~\cite{yurtsever2008}, while broadly tunable Smith--Purcell radiation has been demonstrated from Si nanogratings, with the emission wavelength controlled primarily by the electron velocity and the grating geometry~\cite{roques2019, yang2023}. This freedom comes at the price of a free-electron source and vacuum-compatible electron transport, substantially complicating their integration compared with fully solid-state light sources. Another route that does not rely on a specific electronic transition is thermal emission. Its broadband spectrum can be shaped using photonic crystals and metasurfaces~\cite{baranov2019}, and, in principle, it can be generated by any material with finite optical absorption. However, reaching the near-infrared (NIR) and visible spectral ranges requires high operating temperatures. Narrowband NIR thermal emission from Si photonic crystals has been demonstrated at temperatures around $\SI{1100}{K}$~\cite{oregan2015}, while nanophotonically tailored visible thermal emission has been demonstrated using tungsten filaments operating at approximately $\SI{3000}{\K}$~\cite{ilic2016}.

An alternative route, which is the focus of this work, is to exploit optical transitions between electronic states in the conduction-band manifold, with part of the corresponding transition energies falling into the optical range. These states are generally present in semiconductors and metals, and optical transitions between them are known to give rise to photoluminescence in noble-metal nanostructures~\cite{cai2018, lemasters2024} and hot-carrier electroluminescence in silicon-based electronic devices~\cite{hublitz1992, du2013}. We aim to investigate whether this mechanism can be exploited in Si. Figure~\ref{fig: Fig_1}\textbf{a} maps the total electron-photon transition rate onto the Si conduction-band structure along a high-symmetry path, demonstrating a strongly varying radiative rate across the Brillouin zone (BZ) and a broad range of high-energy states available for light generation.

The existence of the radiative channels in the conduction band does not guarantee efficient light emission. Hot electrons in Si are known to relax predominantly through electron-phonon scattering, with momentum and energy relaxation occurring on femtosecond-to-picosecond timescales~\cite{shah1999, rossi2002, lloydhughes2021, worle2021, wang2024, sjakste2025}. This competition between radiative emission and phonon-mediated relaxation is illustrated in Fig.~\ref{fig: Fig_1}\textbf{b}, showing the total electron-phonon and electron-photon transition rates as a function of the initial-state electron energy. The phonon-mediated relaxation rates exceed the radiative rates by approximately five orders of magnitude. The results presented in Figs.~\ref{fig: Fig_1}\textbf{a} and \textbf{b} are obtained using density functional theory (DFT) and are in good agreement with Refs.~\cite{noffsinger2012, PhysRevLett.112.257402, tandon2015, ponce2016, tanimura2019, sen2022}.

The excitation energy of hot electrons is limited by electron escape from the Si. The corresponding escape threshold is set by the bulk Si electron affinity, $\chi_{\rm Si} = \SI{4.05}{\eV}$~\cite{IoffeSiBand}, and is indicated by the gray shading in Figs.~\ref{fig: Fig_1}\textbf{a},~\textbf{b}. As expected from the dominance of electron-phonon scattering discussed above, even in the case where only electron-phonon and electron-photon interactions are considered, stochastic simulations show that an electron initialized below the escape threshold rapidly loses its excess energy. In Fig.~\ref{fig: Fig_1}\textbf{c}, we plot the electron energy averaged over $10^8$ Monte Carlo (MC) simulations together with a monoexponential fit. The details of the simulations are described in Sec.~\ref{TF}. The characteristic decay rate extracted from the fit, $\gamma \approx 2.9\times10^{12}\mathrm{s}^{-1}$, is consistent with the dominance of phonon scattering over radiative processes shown in Fig.~\ref{fig: Fig_1}\textbf{b} and supports the conclusion that the energy relaxation is driven primarily by electron-phonon interactions. A representative single-electron trajectory (restricted to the lowest conduction band for illustrative purposes) is shown in Fig.~\ref{fig: Fig_1}\textbf{d}, highlighting frequent changes of the electron wave vector $\mathbf{k}$ within the BZ during the relaxation.  The experimentally observed hot-carrier luminescence from Si is typically broadband and weakly spectrally selective~\cite{herzog1989, das1990, uraoka1991, hublitz1992, lacaita1993, selmi1998, du2015}. This shows that the main challenge for hot-electron-based light sources is to make the radiative process stronger than the phonon-mediated processes. 

The overall conclusion in the preceding paragraph is textbook: bulk silicon is not suitable for light sources. The question we ask here is whether recent progress in nanophotonic cavities offers a route to enhance the radiative decay. By increasing the local optical density of states, a cavity can enhance spontaneous emission in its optical mode through the Purcell effect~\cite{purcell1946, hughes2004, lodahl2015}. In Si, nanocavities have been used to enhance and spectrally select weak emission channels in the visible and the infrared ranges~\cite{cho2013, iwamoto2007, lo2011, shakoor2013, gritsch2023}. Such enhancement could allow radiative emission to compete with phonon-mediated cooling in a selected spectral range, turning the broadband and inefficient hot-electron luminescence into a bright and narrow emission line. 

To explore this strategy, we develop a stochastic rate-equation framework coupled to DFT-derived electron-phonon and electron-photon scattering rates for hot-electron dynamics over the full discretized BZ of bulk Si. Stochastic approaches are well established in modelling of semiconductor transport simulations~\cite{jacoboni1977, jacoboni1983, fischetti1988}, decay dynamics in quantum dots~\cite{efros1997, lepeshov2025}, and nanolasers~\cite{andre2020}, and here we apply them to hot-electron relaxation and simulation of the photon-emission events, establishing them for the first time for hot electrons coupled to photonic cavities. Our framework reproduces the time-dependent energy relaxation~\cite{tanimura2019, zheng2023} and hot-electron emission spectra~\cite{bude1992, villa1995, pavesi2002} obtained in prior theoretical works. Going beyond previous studies, we introduce a cavity model in which the spontaneous-emission rate of a selected bright transition is enhanced by a Purcell factor, while all other radiative channels remain unchanged. This allows us to investigate how selective enhancement of a radiative channel modifies the hot-electron relaxation dynamics and emission spectrum.

\section{\label{TF} Theoretical framework}
We model hot-electron relaxation using the coupled rate equations for electronic-state populations on a discretized reciprocal-space grid,
\begin{equation}\label{eq: rate_equation}
\begin{split}
\frac{dN_n^{\mathbf{k}_j}(t)}{dt} =& \sum_{m,l} N_{m}^{\mathbf{k}_{l}}(t)\Gamma_{m,n}(\mathbf{k}_l,\mathbf{k}_j) - \\
&\sum_{m',l'}N_{n}^{\mathbf{k}_{j}}(t)\Gamma_{n,m'}(\mathbf{k}_j,\mathbf{k}_{l'}),
\end{split}
\end{equation}
where each electronic state is specified by a band index, $n$ or $m$, and a wave vector, $\mathbf{k}_j$; 
$\Gamma_{m,n}(\mathbf{k}_l,\mathbf{k}_{j})$ is the transition rate from state $|m,\mathbf{k}_l\rangle$ to state $|n,\mathbf{k}_j\rangle$, and $N_m^{\mathbf{k}_l}(t)$ is the population of state $|m,\mathbf{k}_l\rangle$ at time $t$. 
Figure~\ref{fig: Fig_1}\textbf{d} provides a visualization of our sampling of the reciprocal space. The first term on the right-hand side of Eq.~(\ref{eq: rate_equation}) describes transitions into the state $|n,\mathbf{k}_j\rangle$, and the second term describes transitions out of $|n,\mathbf{k}_j\rangle$. We assume zero lattice temperature, neglect phonon absorption and retain only energy-lowering processes, namely photon emission, phonon emission, and phonon-assisted photon emission. Since we are interested solely in hot-electron emission, our model includes only conduction-band electron states lying below the affinity threshold, while interband recombination is beyond the scope of this study.

The direct photon-emission rate is obtained within the Wigner--Weisskopf approximation for an electronic transition coupled to the quantized electromagnetic field~\cite{soren2009},
\begin{equation}\label{eq: photon_1}
\Gamma_{n_{\rm i}n_{\rm f}}^{\rm photon} (\mathbf{k}) = \frac{n_{\rm r}(\omega)e^2\omega}{3m^2\hbar\varepsilon_0c^3\pi} |\mathbf{p}_{n_{\text{i}}n_{\text{f}}}(\mathbf{k})|^2,
\end{equation}
where $e$, $m$, $\hbar$, $\varepsilon_0$, and $c$ are the elementary charge, the electron mass, the reduced Planck constant, the vacuum permittivity, and the speed of light, respectively. The indices $n_{\rm i}$ and $n_{\rm f}$ denote the initial and final electronic bands with energies $\varepsilon_{\rm i}$ and $\varepsilon_{\rm f}$, respectively, and $\mathbf{k}$ is the initial electron wave vector. The factor $n_{\rm r}(\omega)$ denotes the refractive index at the emitted photon frequency, $\omega = (\varepsilon_{\rm i} - \varepsilon_{\rm f})/\hbar$. The quantity $\mathbf{p}_{n_{\rm i}n_{\rm f}}(\mathbf{k})$ is the momentum matrix element, defined in Eq.~(\ref{eq: p_mn}) and obtained along with the electron dispersion using DFT methods as described in Appendix~\ref{app: numerics}.

The phonon-emission rate is obtained from Fermi's golden rule applied to the electron-phonon interaction Hamiltonian~\cite{giustino2017},
\begin{equation}\label{eq: phonon_1}
\Gamma_{n_{\rm i}n_{\rm f}}^{\rm phonon} (\mathbf{k}, \mathbf{q}) = \frac{2\pi}{\hbar N_{\mathbf{q}}}\sum_{\nu} |g_{n_{\text{i}}n_{\text{f}}}^{\nu}(\mathbf{k}, \mathbf{q})|^2\delta_\sigma\big(\varepsilon_{\rm i} - \varepsilon_{\rm f} - \hbar\omega_\nu(\mathbf{q})\big),
\end{equation}
where $\mathbf{q}$, $\nu$, $\omega_\nu(\mathbf{q})$ are the phonon wave vector, the branch index, and the angular frequency, respectively. The electron-phonon coupling matrix element, $g_{n_{\text{i}}n_{\text{f}}}^{\nu}(\mathbf{k}, \mathbf{q})$, is defined in Eq.~(\ref{eq: p_mn}) and obtained using DFT together with the phonon energies as described in Appendix~\ref{app: numerics}. The factor $N_{\mathbf q}$ is the total number of sampled $\mathbf q$ points in the BZ grid. The term $\delta_\sigma$ denotes a Gaussian function used instead of the Dirac delta function to numerically enforce energy conservation, with the broadening $\sigma$ adapted to the BZ grid sampling (see Appendix~\ref{app: convergence} for convergence study details). The total photon- and phonon-emission rates introduced in Fig.~\ref{fig: Fig_1}\textbf{a}, \textbf{b} are obtained by summing Eq.~(\ref{eq: photon_1}) and Eq.~(\ref{eq: phonon_1}) over all final electronic states allowed by the energy and crystal momentum conservation.

The phonon-assisted photon-emission rate is obtained from second-order perturbation theory~\cite{Madelung1978Chapter9, giustino2017, tiwari2024} and can be expressed as
\begin{equation}\label{eq: phonon-photon_2}
\Gamma_{n_{\rm i}n_{\rm f}}^{\nu} (\mathbf{k}, \mathbf{q}) 
=  n_{\rm r}(\omega )\frac{e^2}{3m^2\hbar\varepsilon_0c^3\pi N_{\mathbf{q}}} \omega\left|A_{n_{\rm i}n_{\rm f}}^{\nu}(\mathbf{k},\mathbf{q})\right|^2,
\end{equation}
where
\begin{equation}\label{eq: A_ninf^nu}
\begin{split}
A_{n_{\rm i}n_{\rm f}}^{\nu}(\mathbf{k},\mathbf{q}) = & \sum_{m_1}\frac{  P_{m_1 n_{\mathrm f}}(\mathbf k+\mathbf q) g^{\nu}_{n_{\mathrm i}m_1}(\mathbf k,\mathbf q)}{\varepsilon_{\mathrm i} - \varepsilon_{m_1} - \hbar\omega_\nu(\mathbf q) + i\eta_{m_1}}+ \\ 
&\sum_{m_2}\frac{g^{\nu}_{m_2 n_{\mathrm f}}(\mathbf k,\mathbf q) P_{n_{\mathrm i}m_2}(\mathbf k)}{\varepsilon_{\mathrm i} -\varepsilon_{m_2}-\hbar\omega + i\eta_{m_2}},
\end{split}
\end{equation}
where $A_{n_{\rm i}n_{\rm f}}^\nu(\mathbf{k},\mathbf{q}) $ denotes an effective second-order phonon-assisted optical matrix element, and $P_{mn}(\mathbf{k}) = (\sum_{\alpha=x,y,z} |p_{mn}^{\alpha}(\mathbf{k})|^2)^{1/2}$ is the magnitude of the optical momentum matrix element. The two terms in Eq.~(\ref{eq: A_ninf^nu}) correspond to the two possible time orderings of the process: phonon emission followed by photon emission, and photon emission followed by phonon emission. The index $m_{1,2}$ labels intermediate electronic bands, and $\eta_{m_{1,2}}$ is a phenomenological broadening that regularizes the intermediate-state denominators. In numerical calculations, we use $\eta_{m_{1,2}} = |\varepsilon_{\rm i}-\varepsilon_{m_{1,2}}|/2$, following Ref.~\cite{villa1995}. For the processes described by these equations, the energy conservation gives $\hbar\omega = \varepsilon_{\rm i}-\varepsilon_{\rm f}-\hbar\omega_\nu(\mathbf q)$. Similar expressions have been successfully applied to bulk systems in Refs.~\cite{villa1995, bude1992, rideau2011, noffsinger2012}. 

Before discussing our results, we would like to stress that our model simulates the relaxation dynamics of a single electron, and electron–electron processes such as impact ionization are therefore not included. Including such processes would require extending the state space to include valence-band states and additional carrier degrees of freedom, leading to substantially higher computational and memory costs. For reference, we provide literature estimates of the corresponding time scales and the electron energies at which these processes become relevant. The electron–electron self-energy vanishes for electron excess energies up to approximately one band-gap energy above the conduction-band minimum (CBM) and increases above this threshold, remaining below $\SI{10}{\meV}$ over the considered energy range, corresponding to characteristic lifetimes longer than approximately $\SI{33}{\fs}$~\cite{PhysRevLett.112.257402}. Impact-ionization rates in Si are reported to be approximately $10^{9}$--$10^{11}~\rm s^{-1}$ for electron excess energies of about 1.5--2 eV above the CBM, increasing to around $10^{12}~\rm s^{-1}$ at 2.5--3 eV and reaching $10^{14}~\rm s^{-1}$ at 4 eV above the CBM~\cite{kotani2018}. For comparison, the electron–phonon rates obtained here reach several hundred $\rm ps ^{-1}$, whereas the electron–photon rates remain below $10~\rm {ns}^{-1}$, as shown in Fig.~\ref{fig: Fig_1}\textbf{b}. These data provide a reference for assessing the choice of initial electron energy relative to the onset of impact ionization, which is discussed in the next section.

\section{\label{TF} Monte Carlo Simulation and Purcell Effect}

We solve the kinetic problem defined by Eq.~(\ref{eq: rate_equation}) using an event-driven MC implementation of the Gillespie algorithm~\cite{gillespie1976, gillespie1977}. Details of the MC numerical scheme are provided in Appendix~\ref{app: MC}. Each simulation cycle tracks an individual electron initialized under specific conditions. We examine two initial-condition protocols:
\begin{enumerate}
    \item \textbf{Fixed-initial-energy excitation}. The electron is initiated in a random state, $|n,\mathbf{k}\rangle$, whose energy falls within the range $E_{\rm i}\pm\Delta E$. We choose $E_{\rm i}=\SI{3.54}{\eV}$ so that it is below the electron-affinity threshold, $\chi_{\rm Si}=\SI{4.05}{\eV}$, while still allowing most of the radiative transitions between conduction-band states during relaxation. The half-width of the energy range $\Delta E = \hbar/\tau_{\rm phon}$ is based on a typical broadening due to electron-phonon scattering with a characteristic time of $\tau_{\rm phon}=\SI{10}{\femto\s}$, consistent with the literature~\cite{PhysRevLett.112.257402, tanimura2019} and the present work. This initial condition may be viewed as an effective representation of a hot electron that could be generated by, e.g., electrical injection or high-energy optical excitation. 
    \item \textbf{Resonant state-selective excitation}. The electron is deterministically initialized in a specific state $|n,\mathbf{k}\rangle$, representing an idealized state-selective excitation. This allows us to investigate the emission of hot electrons when they are initiated in a state resonant with the photonic cavity to maximize the effect of Purcell enhancement on the resonant emission probability.
\end{enumerate}

Once the electron is initialized, the algorithm stochastically selects the next electronic state and calculates the electron waiting time in the current state based on the rates in Eqs.~(\ref{eq: photon_1})--(\ref{eq: phonon-photon_2}), as described in Appendix~\ref{app: MC}. The procedure is repeated until the electron reaches one of the local minima of the conduction band. We refer to this sequence as an MC cycle. During each MC cycle, the algorithm records the electron trajectory in reciprocal space as a function of time, $|n_{\rm initial},\mathbf{k}_{\rm initial}\rangle,~t=0 \rightarrow |n_1,\mathbf{k}_1\rangle,~t_1 \rightarrow ... \rightarrow|n_{\rm min},\mathbf{k}_{\rm min}\rangle,~t_n $, and, if a photon is emitted, the energy of the emitted photon. After performing multiple cycles, we collect statistics over the ensemble of trajectories. 

Our aim is to enhance the hot-electron emission within the NIR spectral range of $1550 \pm \SI{100}{\nm}$ ($0.75-0.86$~eV) using a photonic cavity. This spectral range corresponds to the low-loss window of telecommunication optical fibers and is therefore of high relevance to applications. Moreover, photons at these wavelengths have energies below the Si band gap, which allows low-loss propagation of the photons emitted during hot-electron relaxation. We model the photonic cavity by multiplying the electron-photon scattering rates of transitions at a specific energy by the Purcell factor $F_\textrm{P}$~\cite{unitt2005, lodahl2015},
\begin{multline}\label{eq: photon_cav}
\Gamma_{n_{\rm i}n_{\rm f}}^{\rm photon,cav} (\mathbf{k},\mathbf e_{\rm cav})
= \\
\Gamma_{n_{\rm i}n_{\rm f}}^{\rm photon} (\mathbf{k})\left(F_{\rm P}\underbrace{\frac{|\mathbf{p}_{n_{\text{i}}n_{\text{f}}}(\mathbf{k})\cdot\mathbf e_{\rm cav}|^2}{|\mathbf{p}_{n_{\text{i}}n_{\text{f}}}(\mathbf{k})|^2}}_{\eta_{\rm pol}}+1\right),
\end{multline}
where $F_{\rm P}$ represents the maximum Purcell enhancement for perfect spatial and spectral overlap of a narrow-band cavity with the transitions. $\eta_{\rm pol}$ accounts for the polarization overlap and is given by the squared normalized projection of the optical transition matrix element onto the unit cavity polarization vector, $\mathbf{e}_{\rm cav}$. We choose the cavity polarization to be along the $\textrm{x}$ direction, $\mathbf{e}_{\rm cav}=\mathbf{e}_{\rm x}$, and therefore, the cavity efficiently enhances only the transitions whose transition matrix element, $\mathbf{p}_{n_{\text{i}}n_{\text{f}}}(\mathbf{k})$, has the maximum projection on $\mathbf{e}_{\rm x}$. Since we focus on narrow-band enhancement of photon emission in the NIR spectral range, we search for the maximum of $\eta_{\rm pol}\Gamma_{n_{\rm i}n_{\rm f}}^{\rm photon}$, restricted to transitions with energies within a range of $\Delta\varepsilon_{n_\textrm{i}n_\textrm{f}}$. We also restrict our investigation to states below the electron affinity. The search procedure identified four transitions with identical rates and $n_\textrm{i}=1$ and $n_\textrm{f}=0$, located at 12 symmetry-equivalent $k$-points of the BZ, denoted $\textbf{k}_\star$. For these 12 transitions, $\Delta\varepsilon\approx0.75$~eV, which corresponds to an emission wavelength of $\SI{1648}{\nm}$. The energy of the initial state, $|n_{\rm i} = 1, \mathbf{k}_{\star}\rangle$, is $\SI{2.66}{\eV}$ above the CBM. The $12$ transitions have the same $\Gamma^{\rm photon}$ but different $\eta_{\rm pol}$ due to their different locations in the BZ and thus different projections on $x$. The obtained four transitions are oriented predominantly in the $x$ direction and have a rate of $\Gamma_{n_{\rm i}n_{\rm f}}^{\rm photon} (\mathbf{k})\eta_{\rm pol} = \SI{0.88}{\per\ns}$, while the remaining eight transitions are similarly oriented along the $y$ and $z$ directions. 

\begin{figure}[htbp!]
\centering
\includegraphics[width=1\linewidth] {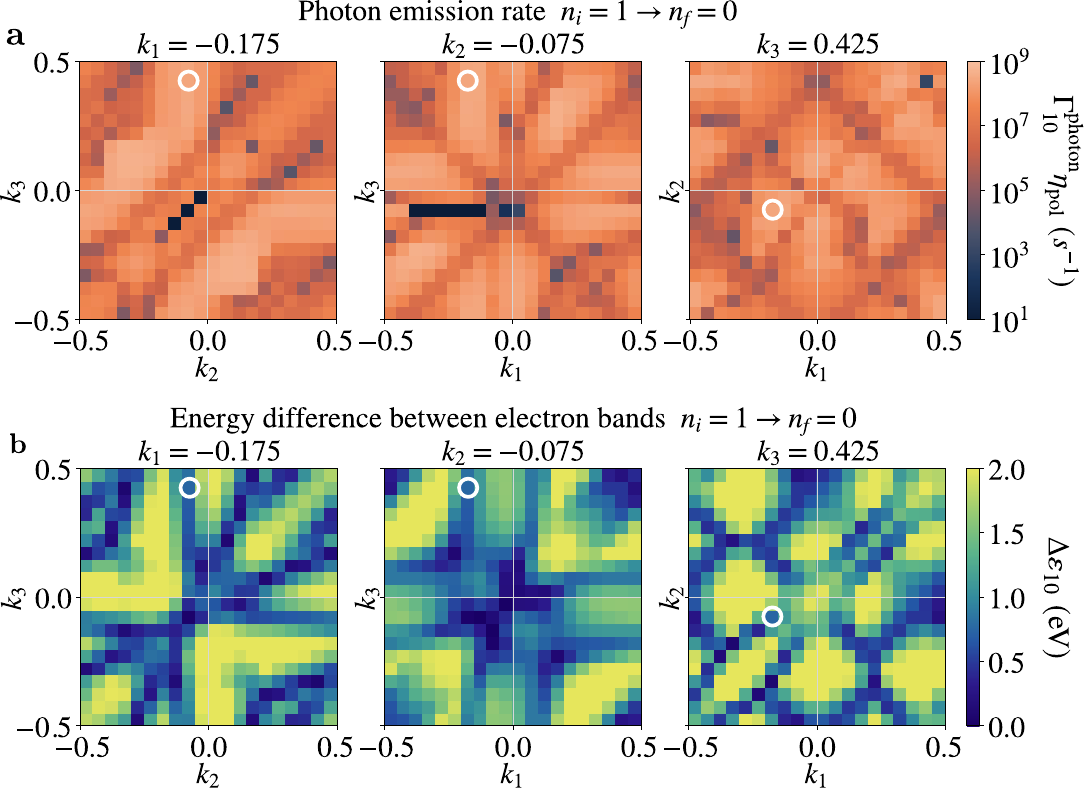}
\caption{\textbf{Identification of a bright infrared transition in reciprocal space.}
\textbf{a} The $x$-polarized direct photon-emission rate for the transition between the second-lowest and lowest conduction bands, shown on three Brillouin-zone slices through the selected state. The panels correspond to fixed reduced wave-vector components $k_1=-0.175$, $k_2=-0.075$, and $k_3=0.425$, where $k_1$, $k_2$, and $k_3$ are the expansion coefficients of $\mathbf{k}$ in the reciprocal-lattice basis.~\textbf{b} The corresponding transition energy, which equals the emitted photon energy for a direct vertical transition. White circles mark the selected bright state used in the resonant state-selective excitation.}
\label{fig: Fig_2}
\end{figure}

Figure~\ref{fig: Fig_2} illustrates the location of one of the obtained bright transitions in the parameter space of $\eta_{\rm pol}\Gamma_{n_{\rm i}n_{\rm f}}^{\rm photon}$ and $\Delta\varepsilon_{n_\textrm{i}n_\textrm{f}}$ as a function of $\mathbf{k}$. The selected state is located at $\mathbf{k}=(-0.175,~-0.075,~0.425)$ in the three-dimensional BZ, and Fig.~\ref{fig: Fig_2} shows slices of the BZ taken at $k_1=-0.175$, at $k_2=-0.075$, and at $k_3=0.425$. From Fig.~\ref{fig: Fig_2}a, we observe that the obtained point has one of the largest $\eta_{\rm pol}\Gamma_{n_{\rm i}n_{\rm f}}^{\rm photon}$ among all transitions with $n_\textrm{i}=1$ and $n_\textrm{f}=0$, while in Fig.~\ref{fig: Fig_2}b, we can filter the NIR spectral band. Since this particular transition has an initial state energy of $\SI{2.66}{\eV}$ above the CBM, the transition may, in principle, also be quenched by impact ionization, as discussed in Sec.~\ref{TF}. We therefore also find a bright NIR transition whose initial state lies less
than one band-gap energy above the CBM, i.e., below the impact-ionization threshold. We find $12$ symmetry-equivalent $\mathbf{k}$-points with an initial energy of $\SI{1.05}{\eV}$ above the CBM featuring a maximal photon-emission rate, when projected onto the $x$-polarized $\mathbf e_{\rm cav}$, of $\Gamma_{n_{\rm i}n_{\rm f}}^{\rm photon}(\mathbf{k})\eta_{\rm pol}=\SI{0.04}{\per\ns}$. The corresponding emission energy and wavelength for this transition are $\SI{0.76}{\eV}$ and $\SI{1626}{\nm}$, respectively. Further, we consider this lower-energy state alongside the higher-energy bright state in the simulations.

%

\section{\label{Results} Results and Discussion}
\begin{figure}[htbp!]
\centering
\includegraphics[width=0.8\linewidth] {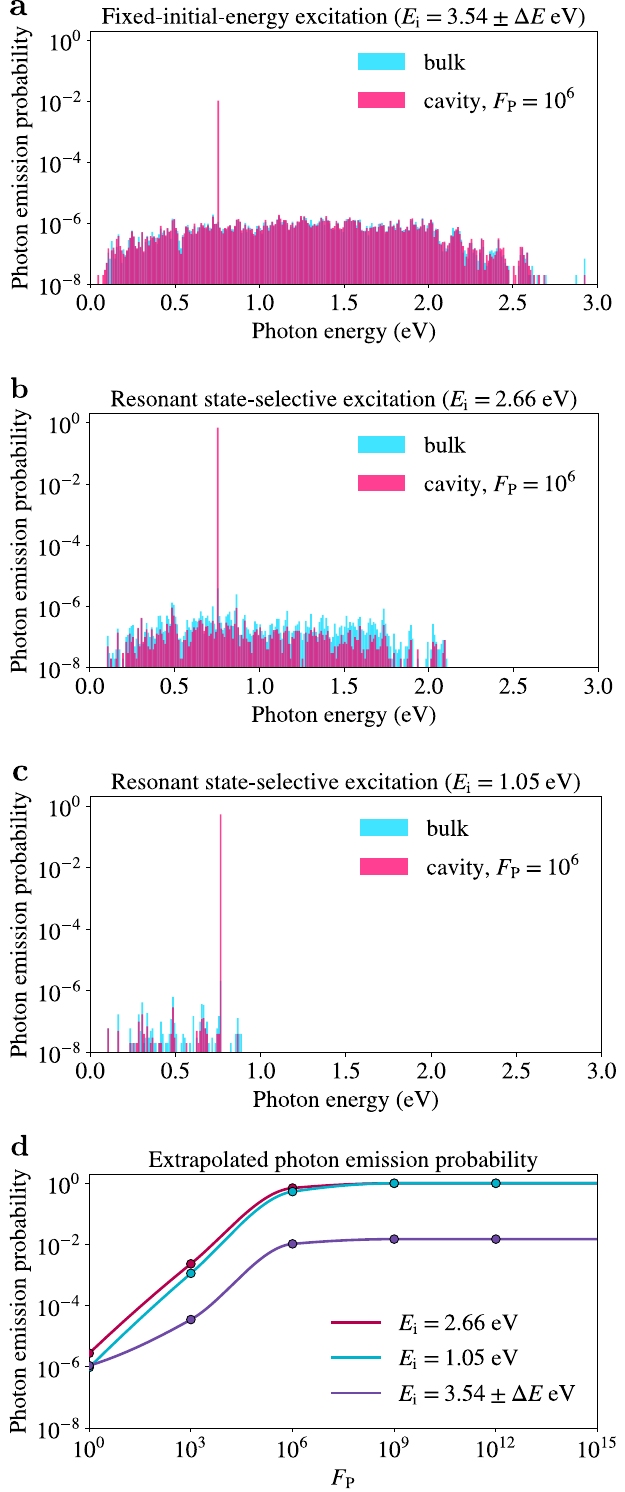}
\caption{\textbf{Hot-electron photon-emission spectra.}
\textbf{a} Photon-emission spectrum obtained by binning emitted photon energies from $10^8$ MC trajectories for the fixed-initial-energy excitation. The cyan histogram shows the bulk-Si result without cavity enhancement, and the magenta histogram shows the cavity-enhanced result for $F_{\rm P}=10^6$. The horizontal axis represents the emitted photon energy, and the vertical axis shows the number of emitted photons in each energy bin normalized by the total number of MC trajectories, giving the photon-emission probability per trajectory.
\textbf{b, c} The photon-emission probability for the resonant state-selective excitation simulations initialized at the states with energies of $\SI{2.66}{\eV}$ and $\SI{1.05}{\eV}$ above the CBM, respectively, using the same binning and normalization as in \textbf{a}. 
\textbf{d} Photon-emission probability at the cavity-resonant transition energy as a function of the Purcell factor. The dots show the data extracted directly from the histograms, and the curves represent interpolated and extrapolated values. The three colors correspond to the excitation schemes from \textbf{a}, \textbf{b} and \textbf{c}.}
\label{fig: Fig_3}
\end{figure}

Using the MC framework and the cavity-enhancement model described above, we simulate the photon emission statistics over $N_{\rm c} = 10^8$ independent trajectories on a uniform $20\times20\times20$ $k$-point grid in the discretized BZ. Details regarding the convergence with respect to the number of MC cycles and the BZ sampling are provided in Appendix~\ref{app: convergence}. The resulting emission spectra are shown in Fig.~\ref{fig: Fig_3}. A direct comparison between the bulk and cavity-enhanced spectra for a fixed initial-energy excitation is presented as histograms in Fig.~\ref{fig: Fig_3}\textbf{a}. To construct these histograms, the emitted photon energies are binned, and the photon count within each interval is normalized by the total number of MC trajectories, $N_{\rm c}$. Consequently, the vertical histogram axis represents the photon emission probability per MC trajectory within a given energy bin. In these simulations, the cavity resonance is tuned to the bright transition obtained in Fig.~\ref{fig: Fig_2}. Apart from the resonant feature, both the bulk and cavity-enhanced spectra exhibit a broad spectral component extending from $0$ to approximately $\SI{3}{\eV}$. This broad energy distribution reflects the fact that an electron initialized high in the conduction band scatters through a large number of electronic states during its relaxation toward the CBM, thereby enabling multiple radiative transitions. The obtained bulk spectrum is consistent with experimentally observed hot-carrier luminescence from Si, which is typically broadband and weakly spectrally selective~\cite{herzog1989, das1990, uraoka1991, hublitz1992, lacaita1993, selmi1998, du2015}. While the bulk emission probability remains below $10^{-6}$ across the entire energy range, the cavity-enhanced spectrum exhibits a narrow peak at the resonance energy, corresponding to an enhancement of approximately four orders of magnitude relative to the bulk emission probability at the same photon energy.

Next, we analyze the resonant state-selective excitation scheme. As described in the previous section, we consider two initial electronic states in the MC simulations, selected as the states with the highest NIR photon-emission rate projected onto $\mathbf{e}_{x}$ among those lying below the affinity energy and below the impact-ionization threshold. These states correspond to $E_{\rm i}=\SI{2.66}{\eV}$ and $E_{\rm i}=\SI{1.05}{\eV}$, respectively. For each selected initial state, we perform both bulk and cavity-coupled simulations using identical initial conditions. The results of these simulations are shown in Fig.~\ref{fig: Fig_3}\textbf{b} and \textbf{c}. For the simulations initialized at $E_{\rm i}=\SI{2.66}{\eV}$, the bulk emission spectrum remains broad because the electron can access a substantial number of states during relaxation, giving rise to multiple possible radiative transitions. In contrast, for $E_{\rm i} = \SI{1.05}{\eV}$, the spectrum is restricted to photon energies below approximately $\SI{1}{\eV}$ and the bulk emission is weaker, reflecting the shorter relaxation cascade and the reduced number of accessible radiative transitions.

Figure \ref{fig: Fig_3}\textbf{d} shows calculated photon emission probability at the cavity resonance energy as a function of $F_{\rm P}$ for all three initial conditions. For $F_{\rm P}=10^6$, the resonant emission probability reaches approximately $53\%$ and $70\%$ for $E_{\rm i}=\SI{1.05}{\eV}$ and $\SI{2.66}{\eV}$, respectively. For much stronger enhancement, $F_{\rm P}=10^9$, the resonant emission probability approaches unity for both initial states. This indicates that, under sufficiently strong Purcell enhancement, the resonant radiative transition becomes the dominant relaxation pathway, which overwhelms the phonon-mediated decay from the initial state. Notably, this conclusion holds for bright states both above and below the impact-ionization threshold. Because impact ionization is not included in our model, the near-unity emission does not rely on this approximation, since it can also be achieved by selecting an initial state below the impact-ionization threshold. In contrast, for the fixed-initial-energy excitation, the resonant emission probability saturates well below unity even at very large $F_{\rm P}$. This limitation occurs because only a fraction of the trajectories reach one of the bright states during the relaxation cascade. Once a bright state is reached, strong Purcell enhancement makes radiative emission overwhelmingly more probable than phonon-mediated scattering out of that state.

Our phenomenological initial conditions can be experimentally realized in several ways. High-energy electrons in Si can be generated electrically through high-field acceleration and avalanche processes~\cite{poirier1969}, through tunnel injection~\cite{chang1985}, or optically using ultrafast laser excitation~\cite{tanimura2019, worle2021}. State-selective excitation is more challenging, but tuning the pump photon energy can restrict the accessible optical transitions, while a spatially confined near field provides additional momentum components that enable nonvertical transitions in Si~\cite{novotny2012,noda2019}.  Experimental evidence for this mechanism has been reported in Si using Au nanostructures smaller than $\SI{3}{\nm}$~\cite{kharintsev2024}. This approach could facilitate selective excitation of electronic states in both energy and momentum.

In addition to controlling the initial electron distribution, realization of the proposed emission mechanism requires an optical cavity capable of strongly enhancing the selected transition. Deep-subwavelength field confinement has been demonstrated experimentally in Si dielectric nanocavities~\cite{hu2018, ouyang2024}, including topology-optimized bowtie cavities~\cite{albrechtsen2022} and self-assembled nanobeams with atomic-scale gaps~\cite{babar2023}, while theoretical studies predict strong Purcell enhancement in topological Si bowtie cavities~\cite{vladimirova2024}. Three-dimensional Si photonic crystals with complete photonic bandgaps have already been demonstrated experimentally~\cite{adhikary2024}, offering a route to suppressing radiative leakage in all directions. Combining such structures with topology-optimized cavity designs could further enhance optical confinement~\cite{rasmus2026}. 

\section{Conclusion}
We have established an MC model for simulating hot-electron emission spectra in Si coupled to a photonic cavity, based on electron and phonon band structures and scattering rates obtained with DFT. Our stochastic model describes both photon- and phonon-mediated transitions, and find that Purcell enhancement of the radiative rate of a bright transition can reshape the hot-electron emission spectrum in Si and produce a narrow spectral feature at a target photon energy. For an electron initialized directly in the selected bright state, the resonant emission probability approaches unity at sufficiently large Purcell factors, whereas for randomized initial conditions it saturates below unity because the emission probability is limited by the fraction of relaxation pathways that reach the bright-state manifold. We note that reaching such efficiencies would require substantial improvements to the experimentally obtained Purcell factors. To our knowledge, the highest Purcell factor ever reported is 2541~\cite{chen2026}.

The underlying idea of selectively enhancing hot-carrier radiative channels is not specific to Si. Purcell-enhanced hot-electron photoluminescence has been observed experimentally in plasmonic gold nanostructures, including single Au nanorods, where the localized surface-plasmon resonance enhances radiative recombination of hot carriers~\cite{cai2018}, and gap-plasmon nanocavities where coupling to strongly confined optical modes substantially enhances intrinsic Au luminescence~\cite{lumdee2014, lemasters2024}. More broadly, the framework developed here provides a way to examine how selective enhancement of particular radiative transitions competes with nonradiative relaxation in crystalline materials with complex electronic-state manifolds. Our results suggest that cavity-enhanced hot-electron emission may provide a route toward spectrally selective emission if sufficiently strong Purcell enhancement of the targeted radiative channel can be realized.

\begin{acknowledgments} The authors thank Jesper M\o{}rk for fruitful discussions and valuable feedback on the manuscript. A.V.V. is also grateful to George Kountouris for valuable comments on the manuscript and personal support.
A.V.V., S.L., and S.S. gratefully acknowledge financial support from the European Research Council (101045396 - SPOTLIGHT); Innovationsfonden (4356-00007B - EQUAL); Danmarks Grundforskningsfond (DNRF147 - NanoPhoton); Villum Fonden (VIL84095 - HYPER). J.S. gratefully acknowledges support from the ANR DragHunt project ANR-24-CE50-3505. 
\end{acknowledgments}

\appendix
\section{Numerical details}\label{app: numerics}
Electron energies are calculated using density functional theory (DFT) as implemented in the GPAW package~\cite{GPAW, ASE}. Silicon (Si) is modeled as a face-centered cubic (FCC) lattice with a lattice constant of $a = \SI{5.47}{\angstrom}$. The exchange-correlation energy is treated within the Perdew--Burke--Ernzerhof (PBE) generalized-gradient approximation. The Kohn--Sham states are expanded using linear combinations of atomic orbitals (LCAO)~\cite{LCAO} with a double-zeta polarized (DZP) basis set, and the real-space grid spacing is set to $h = \SI{0.16}{\angstrom}$. Electronic occupations are described using a Fermi--Dirac smearing of $\SI{0.01}{\eV}$, introduced for numerical convergence of the self-consistent field (SCF) cycle. SCF calculations are carried out on uniform Monkhorst--Pack $k$-point meshes. Point-group and time-reversal symmetries are disabled to explicitly retain all $k$-points in the Brillouin zone (BZ). The convergence criteria are $\SI{2e-5}{\eV}$ for the total energy, $10^{-5}$ for the density, and $\SI{1e-5}{\eV/\angstrom}$ for the forces.

The optical transition matrix elements, described by Eq.~(\ref{eq: p_mn}), 
\begin{equation}\label{eq: p_mn}
\mathbf{p}_{n_{\text{i}}n_{\text{f}}}(\mathbf{k}) = -i\hbar\langle n_{\text{f}}, \mathbf{k} |\nabla|n_{\text{i}}, \mathbf{k}\rangle,
\end{equation}
are computed directly from the converged SCF wave functions using the \texttt{get\_momentum\_transitions} module of the GPAW package. The calculation explicitly accounts for the non-local parts of the pseudopotentials to ensure the gauge invariance of the matrix elements. 

The electron-phonon perturbation potentials are obtained via the small displacement method~\cite{PHON} in a $4\times4\times4$ supercell using the GPAW electron-phonon module. The electron-phonon matrix elements are evaluated in the Bloch representation as:
\begin{equation}\label{eq: g_pn}
g_{n_{\text{i}}n_{\text{f}}}^{\nu}(\mathbf{k}, \mathbf{q}) = \frac{1}{\sqrt{2\omega_{\nu}(\mathbf{q})}}\sum_{a,\alpha} u_{a\alpha}^{\nu}\langle n_{\text{f}}, \mathbf{k} + \mathbf{q}|\partial_{a\alpha}V|n_{\text{i}}, \mathbf{k}\rangle,
\end{equation}
where $u_{a\alpha}^{\nu}$ is the mass-scaled polarization vector for atom $a$ shifted in direction $\alpha$, and $\partial_{a\alpha}V$ is the derivative of the Kohn--Sham potential. The calculated electron and phonon dispersion relations, along with the matrix elements, are subsequently used as inputs for the Monte Carlo (MC) simulations, described in Appendix~\ref{app: MC}.

\section{Event-driven Monte Carlo implementation}\label{app: MC}

The MC procedure is coupled to the DFT data described in Appendix~\ref{app: numerics}. The input data are the electron energies defined on a discretized BZ and the transition rates out of each electron state $|n,\mathbf{k}_j\rangle$, described by Eqs.~(\ref{eq: photon_1})--(\ref{eq: phonon-photon_2}). A single electron state is defined by the band index, $n$, and a point on the discretized BZ grid, $\mathbf{k}_j$. In the calculations, we retain the four lowest conduction subbands, $N_{\rm b}$, because only these bands contain states below the Si electron affinity, as shown in Fig.~\ref{fig: Fig_1}\textbf{a}. If $N_{\rm BZ}$ is the number of discretized BZ points, the total number of electron states is $N_{\rm s} = N_{\rm b} N_{\rm BZ} $. For storage, the pair $(n,k_j)$ is mapped onto a single integer state index:
\begin{subequations}\label{eq: rate_matrix_indexes}
\begin{align}
    I(n,j) &= nN_{\rm BZ} + j, \qquad I \in [0,N_s - 1], \\
    j &= I \bmod N_{\rm BZ}, \qquad j \in [0,N_{\rm BZ} -1 ], \\
    n &= \left\lfloor \frac{I}{N_{\rm BZ}} \right\rfloor, \qquad n \in [0,N_b - 1].
\end{align}
\end{subequations}
\begin{figure}[htbp!]
\centering
\includegraphics[width=0.5\linewidth] {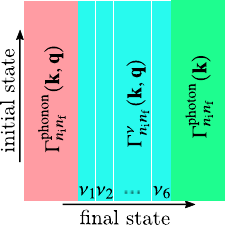}
\caption{\textbf{Schematic block structure of the transition rate matrix, $A_0$.} Each row corresponds to an initial electron state, $|n,\mathbf{k}_j\rangle$, and each column corresponds to an allowed transition channel. The electron-phonon block (pink) contains phonon-mediated transitions between electron states, the phonon-assisted photon-emission block (blue) is divided into six subblocks corresponding to the six phonon branches, $\nu_{1...6}$, and the direct photon-emission block (green) contains the vertical optical transitions.}
\label{fig: A0}
\end{figure}
All transition rates are stored in a matrix, $A_0$. The row index of $A_0$, $R$, labels the electron state before the transition and is calculated using Eq.~(\ref{eq: rate_matrix_indexes}), while the column index, $C$, labels an allowed transition channel. The matrix $A_0$ has a block structure shown schematically in Fig.~\ref{fig: A0}. The first block contains the electron-phonon scattering rates. For each initial electron state, this block lists all allowed phonon-mediated transitions to final electron states on the discretized BZ grid and has a dimension of $N_{\rm s}\times N_{\rm s}$. The second block contains the phonon-assisted photon-emission rates. It is divided into six subblocks, corresponding to the six phonon branches, each of which has a dimension of $N_{\rm s}\times N_{\rm s}$. Within the first block and the six subblocks of the second block, the column index determines the electron state after the transition via Eq.~(\ref{eq: rate_matrix_indexes}). The third block contains the direct electron-photon transition rates. Since the photon momentum is negligibly small on the scale of the BZ, this block contains only vertical transitions and has a dimension of $N_{\rm s}\times N_{\rm b}(N_{\rm b} - 1)$. The column index in this block refers to the band index of the final state.

For each electron state, $|n,\mathbf{k}_j\rangle$, the total escape rate is the sum of all columns in the corresponding row of the matrix $A_0$: $A_{\rm tot} (R) = \sum_C A_0(R,C)$. Then, the normalized transition-probability matrix is obtained by dividing each row of $A_0$ by the corresponding total rate: $A_{\rm norm~prob}(R, C) = A_0(R, C)/{A_{\rm tot}(R)}$. The cumulative probability matrix is defined as $ A_{\rm cum~prob} (R, C) = \sum_{C'=0}^{C'=C}  A_{\rm norm~prob}(R, C')$. By construction, the last nonzero element of each row of $A_{\rm cum~prob}$ is equal to unity. Further, $A_{\rm tot}$ and $A_{\rm cum~prob}$ are used in MC simulations.

A single MC trajectory proceeds as follows. First, the initial electron state $|n,\mathbf{k}_j\rangle$ is selected and converted into the flattened row index $R_{\rm init}$ using Eq.~(\ref{eq: rate_matrix_indexes}). The simulation time is set to $t=0$. At each MC step, two independent random numbers, $r_1,~r_2\in(0,1)$, are generated from a uniform distribution. The first random number, $r_1$, selects the next transition channel. Specifically, for the current state $R_{\rm init}$, the algorithm finds the smallest channel index, $C$, satisfying $ A_{\rm cum~prob}(R_{\rm init}, C) \ge r_1$. This channel uniquely determines both the type of event (electron-phonon scattering, direct photon emission, or phonon-assisted photon emission) and the next electron state, based on the column number and the block structure of $A_{0}$. The second random number, $r_2$, determines the waiting time before the transition. Since the total escape rate from the current state is $A_{\rm tot}(R_{\rm init})$, the waiting time is exponentially distributed and is sampled as $ \Delta t= -\frac{\ln r_2}{A_{\rm tot}(R_{\rm init})}$. The simulation time is then updated according to $t \rightarrow t+\Delta t$, and the electron state is updated. If the selected event is radiative, the photon energy and emission time are recorded. Each trajectory is propagated until the electron reaches a local conduction-band minimum.

\section{Convergence}\label{app: convergence}

To separate the convergence with respect to the BZ sampling from the stochastic noise of the MC procedure, we systematically vary two simulation parameters: the number of MC cycles, $N_{\rm c} = 10^5, 10^6, 10^7, 10^8$, and the electronic $\mathbf{k}$-point mesh. The electronic states are sampled on uniform $N_{\rm k}\times N_{\rm k}\times N_{\rm k}$ meshes with $N_{\rm k}=8,~12,~16,~20$. The linear mesh sizes are chosen to be multiples of four in order to remain commensurate with the $4^3$ phonon supercell used in the calculation, as described in Appendix~\ref{app: numerics}. The finest mesh, $N_{\rm BZ} = 20^3$, is the largest BZ sampling accessible within the available computational resources.
\begin{figure}[htbp!]
\centering
\includegraphics[width=1\linewidth] {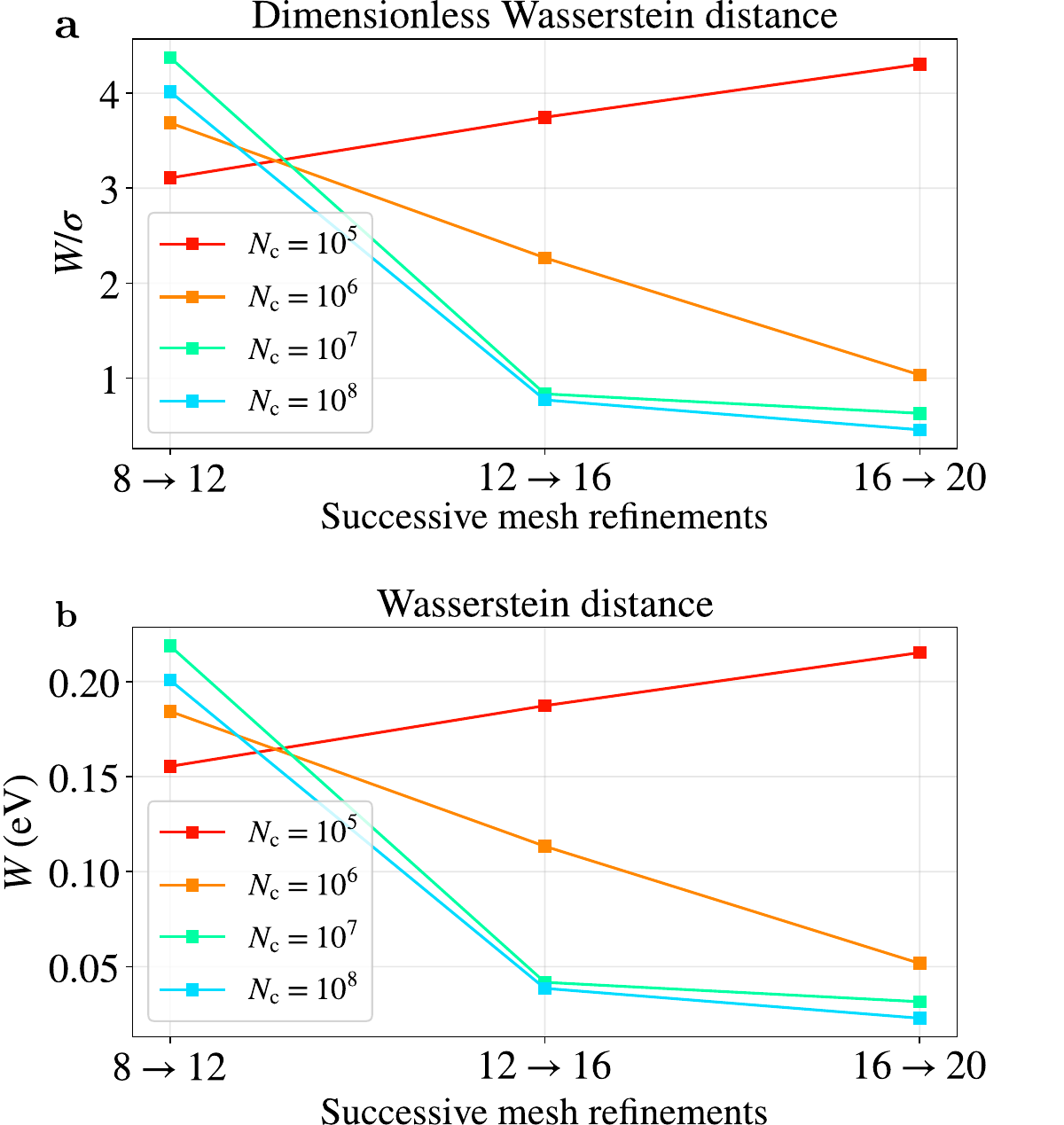}
\caption{\textbf{Convergence analysis of the hot-electron photon emission spectra using the first-order Wasserstein distance.} \textbf{a} Absolute Wasserstein distance $W$ in eV and \textbf{b} dimensionless distance $W/\sigma$ as functions of successive mesh refinements for different numbers of Monte Carlo trajectories $10^5 \le N_{\rm c} \le 10^8$.}
\label{fig: W1}
\end{figure}

To quantify the convergence with respect to $N_{\rm k}$ and $N_{\rm c}$, we compare the hot-electron photon emission spectra obtained on successive meshes for the randomized-initial-state MC protocol described in the main text. For this purpose, we compute the first-order Wasserstein distance, $W$, between the cumulative distribution functions (CDFs) of the emitted photon energies~\cite{villani2009}. We calculate $W$ directly from the sorted lists of individual photon energies. The CDFs are normalized by the total number of recorded photons in each simulation, ensuring a consistent comparison regardless of the absolute photon counts. In the present context, $W$ can be interpreted as the average photon-energy displacement required to transform one normalized distribution into another. Therefore, $W$ has units of energy, as shown in Fig.~\ref{fig: W1}\textbf{a}. To relate this distance to the numerical energy resolution, we evaluate the dimensionless ratio $W/\sigma$, Fig.~\ref{fig: W1}\textbf{b}, where $\sigma$ is the Gaussian broadening used to represent the energy-conservation delta functions in the transition rates, Eq.~(\ref{eq: phonon_1}). The systematic decrease of $W$ with the mesh refinement shows that the physical convergence is asymptotically approached. Specifically, upon the transition from the $12^3 \rightarrow 16^3$ to the $16^3 \rightarrow 20^3$ mesh, the dimensionless distance $W/\sigma$ drops below unity for both $N_{\rm c} = 10^7$ and $10^{8}$. Since the remaining spectral shift is smaller than the intrinsic energy broadening, $\sigma$, the spectra obtained on the $16^{3}$ and $20^{3}$ meshes are practically identical within the numerical resolution of our method. Therefore, we conclude that the $16^{3}$ mesh combined with $N_{\rm c} \ge 10^7$ provides a sufficiently converged description of the hot-electron photon emission.

A separate convergence test is not carried out for the cavity-enhanced simulations because the simplified cavity model considered here selectively enhances a fixed set of symmetry-related transitions at a particular $\mathbf{k}$ point that is explicitly represented on the $20^3$ BZ mesh. Consequently, comparing cavity-enhanced spectra obtained on different meshes would not constitute a systematic refinement of the same cavity-coupled transition. The bulk convergence demonstrated above instead verifies that the sampling is sufficiently dense to represent the electron–phonon relaxation pathways relevant on the numerical energy scale set by $\sigma$.
\begin{figure}[htbp!]
\centering
\includegraphics[width=0.8\linewidth] {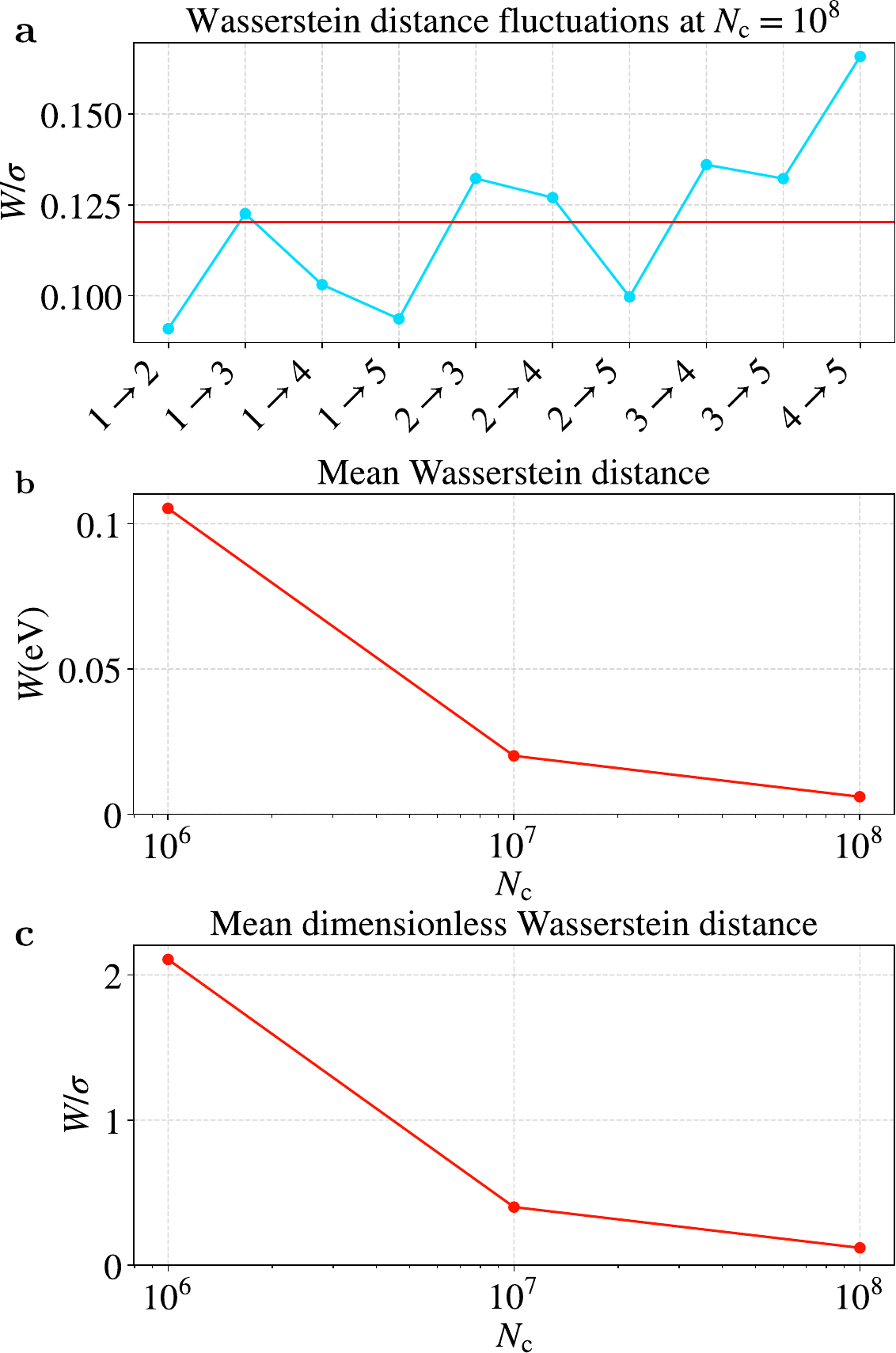}
\caption{\textbf{Stochastic noise analysis of the Monte Carlo (MC) procedure on a fixed $20^3$ BZ mesh.} For each trajectory count, $N_{\rm c}=10^6, 10^7,$ and $10^8$, five independent MC simulations are performed using identical physical and numerical parameters but independent random-number sequences, resulting in a total of 15 simulations. \textbf{a} Dimensionless Wasserstein distance $W/\sigma$ for all 10 pairwise comparisons between the five runs at $N_{\rm c}=10^8$. The solid horizontal line indicates the mean value, $\langle W/\sigma\rangle\approx0.12$. \textbf{b} Mean absolute Wasserstein distance, $\langle W\rangle$, in eV and \textbf{c} mean dimensionless distance, $\langle W/\sigma\rangle$, as a function of $N_{\rm c}$. Each point in \textbf{b} and \textbf{c} represents the mean over the 10 pairwise comparisons, analogous to those shown in \textbf{a}.}
\label{fig: W2}
\end{figure}

We begin by isolating the intrinsic stochastic uncertainty of the MC procedure on the finest $20^{3}$ BZ mesh. For each value of $N_{\mathrm{c}}=10^6, 10^7, 10^8$, we execute five independent MC simulations under completely identical initial conditions and numerical settings. The only difference between these runs is the random-number sequence used to sample the stochastic transitions, which is generated using a different random seed for each simulation. The five runs therefore represent independent stochastic realizations of the same physical problem, and any differences between them provide a direct measure of the MC sampling noise. We quantify these differences by calculating the Wasserstein distance between every pair of runs. Five independent simulations yield $C_5^2 = 10$ unique pairwise comparisons, shown for $N_{\rm c} = 10^8$ in Fig.~\ref{fig: W2}\textbf{a}. This pairwise comparison allows us to assess whether $N_{\mathrm{c}}=10^8$ is sufficiently large to suppress the stochastic noise and render the MC simulations statistically equivalent and reproducible.

At a low trajectory count of $N_{\rm c} = 10^6$, the simulation is statistically unstable, exhibiting a high noise floor with a mean dimensionless distance of $\langle W/\sigma \rangle \approx 2.1$, as shown in Fig.~\ref{fig: W2}\textbf{c}. Increasing the trajectory count systematically suppresses this uncertainty, as demonstrated by the clear scaling behavior in Figs.~\ref{fig: W2}(b) and (c). Specifically, at $N_{\rm c} = 10^7$, the mean noise floor $\langle W/\sigma \rangle$ drops to approximately $0.4$, and it further collapses to $\langle W/\sigma \rangle \approx 0.12$ at $N_{\rm c} = 10^8$. This independent test rigorously proves that the convergence observed in Fig.~\ref{fig: W1} at $N_{\rm c} \ge 10^7$ reflects true geometric mesh convergence rather than a random artifact.

\section{Model verification}\label{app: verification}

\begin{figure}[htbp!]
\centering
\includegraphics[width=0.9\linewidth] {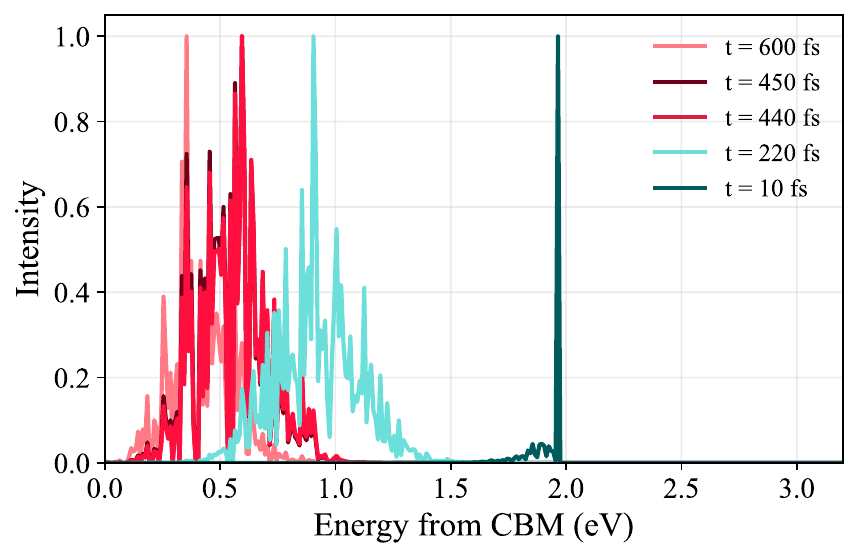}
\caption{\textbf{Electron energy distributions obtained from Monte Carlo simulations with $10^8$ trajectories.} All trajectories were initialized in the
$\Gamma_{2'}^{\rm c}$ electron state. The electron energy is referenced
to the conduction-band minimum (CBM), and the vertical axis shows the
normalized to unity electron population.}
\label{fig: Tanimura}
\end{figure}

To validate our MC model, we calculate the electron energy distribution at
$t = 10,~220,~440,~\SI{450}{\fs}$ and $t = \SI{600}{\fs}$ from $10^8$ stochastic electron
trajectories initialized at the $\Gamma_{2'}^{\rm c}$ conduction-band state. As shown in Fig.~\ref{fig: Tanimura}, the electron population remains mainly at
high excess energies of about $\SI{2}{\eV}$ at $t = \SI{10}{\fs}$, whereas by
$t = \SI{450}{\fs}$ it is redistributed toward lower energies close to the
conduction-band minimum. This relaxation trend is consistent with the
time-resolved photoemission measurements of photoexcited silicon reported in
Ref.~\cite{tanimura2019} and with the nonadiabatic molecular dynamics
calculations of Ref.~\cite{zheng2023}.

\bibliography{main}

\end{document}